\documentclass[pdflatex,sn-nature]{sn-jnl}%

\usepackage{graphicx}%
\usepackage{multirow}%
\usepackage{amsmath,amssymb,amsfonts}%
\usepackage{amsthm}%
\usepackage{mathrsfs}%
\usepackage[title]{appendix}%
\usepackage{xcolor}%
\usepackage{textcomp}%
\usepackage{manyfoot}%
\usepackage{booktabs}%
\usepackage{algorithm}%
\usepackage{algorithmicx}%
\usepackage{algpseudocode}%
\usepackage{listings}%
\usepackage{bm}
\usepackage{siunitx}
\usepackage{numprint}
\usepackage[export]{adjustbox}

\renewcommand{\i}{\mathrm{i}}
\newcommand{\e}{\mathrm{e}}

\renewcommand{\vec}[1]{\mathbf{#1}}

\DeclareMathOperator*{\argmin}{arg\,min}
\DeclareMathOperator*{\argmax}{arg\,max}

\theoremstyle{thmstyleone}%

\theoremstyle{thmstyletwo}%

\theoremstyle{thmstylethree}%

\begin{document}

\title[Digital confocal retinal imaging]{Digital confocal imaging of \textit{in vivo} human retina\\using oblique illumination}

\author[1]{\fnm{N.P.} \sur{Klooster}}\email{n.p.klooster@vu.nl}

\author[1,2]{\fnm{F.} \sur{Zeisberger}}\email{felix.zeisberger@uni-bielefeld.de}

\author[1]{\fnm{S.A.} \sur{Thakur}}\email{s.a.thakur@vu.nl}

\author[1]{\fnm{J.R.} \sur{Hagen}}\email{j.r.hagen@vu.nl}

\author[1,2]{\fnm{S.} \sur{Eggert}}\email{sophie.eggert@uni-bielefeld.de}

\author[1,2]{\fnm{U.} \sur{Najar}}\email{ulysse.najar@uni-bielefeld.de}

\author*[1,2]{\fnm{D.} \sur{Hillmann}}\email{dierck.hillmann@uni-bielefeld.de}

\affil[1]{\orgdiv{Department of Physics}, \orgname{Vrije Universiteit Amsterdam}, \orgaddress{\city{Amsterdam}, \country{The~Netherlands}}}
\affil[2]{\orgdiv{Faculty of Physics}, \orgname{Universität Bielefeld}, \orgaddress{\city{Bielefeld}, \country{Germany}}}

\abstract{High-resolution 3D retinal imaging is typically achieved with confocal optical coherence tomography (OCT) using hardware adaptive optics (AO) to correct ocular aberrations. However, due to a physical confocal pinhole, limited depth of field and anisoplanatism, the imaging is local: diffraction-limited resolution is only achieved over a limited field of view (FOV) and depth. Here, we demonstrate oblique illumination OCT of \textit{in vivo} retina, which overcomes these constraints through efficient data acquisition and computational methods. Oblique illumination OCT acquires images at different illumination angles, and combines them coherently in post-processing to synthesize a digital confocal volume. We identify a fundamental ambiguity between sample motion and optical aberrations under oblique illumination and develop an iterative correction strategy to overcome it, enabling \textit{in vivo} imaging. Our approach further corrects aberrations across hundreds of isoplanatic patches, producing a high-resolution 3D confocal volume with a $5.5^\circ \times 5.5^\circ$ FOV and consistent sensitivity across depth, while also enabling speckle-noise reduction. We resolve central foveal cones, and visualize Henle fibers, retinal ganglion cells (RGCs) and retinal pigment epithelial (RPE) cells within a 1.3-second measurement. By using oblique illumination and powerful computational methods, we pave the way to unprecedented image quality in retinal imaging.}

\keywords{OCT, retina, in vivo, adaptive optics, computational adaptive optics, oblique illumination, reflection matrix}

\maketitle

\newpage
\section{Introduction}\label{sec1}
Optical imaging of retinal morphology at diffraction-limited resolution provides important insights into diseases and is used for clinical and basic research in ophthalmology and neurology \cite{miller_cellular-scale_2020, williams_evolution_2023, morgan_twenty-five_2023}. The state-of-the-art for imaging the human retina is confocal adaptive optics optical coherence tomography (AO-OCT) that acquires 3D tomograms while using a deformable mirror to compensate the eye's aberrations \cite{kocaoglu_imaging_2011, felberer_adaptive_2014, jonnal_review_2016}.

However, high-resolution confocal retinal AO-OCT is inherently only achieved locally and is restricted to a limited depth of field (DOF) and small field of view (FOV) \cite{hampson_adaptive_2021}. A higher numerical aperture (NA) increases resolving power but restricts the DOF (Rayleigh range \SI{6.7}{\um} at 0.2 NA in air), while confocality decreases sensitivity away from the focusing plane \cite{liu_computational_2017, sasaki_extended_2012, pircher_review_2017}. In addition, AO is typically restricted to a single isoplanatic patch (around $300 \times 300$ µm in the human retina \cite{huang_biometry_2024, bedggood_characteristics_2008}) and increases system complexity. At the same time, the correction is limited by the number of actuators in the waveshaping device \cite{doble_requirements_2007, jonnal_review_2016, hampson_adaptive_2021}.

Computational adaptive optics (CAO) aims to overcome these hardware limitations by correcting aberrations in post-processing \cite{adie_computational_2012, kumar_subaperture_2013, hillmann_computational_2019}. In principle, this enables corrections throughout the volume using an arbitrary number of degrees of freedom. However, no technique has been able to determine aberrations in the retina with sufficient precision to make full use of the available corrective degrees of freedom. Moreover, applying CAO to confocal OCT requires elaborate tracking or correction schemes to ensure lateral phase stability \cite{ralston_interferometric_2007, zawadzki_progress_2014, shemonski_computational_2015}. In contrast, full-field systems are inherently laterally phase-stable by acquiring all lateral points simultaneously using area illumination and camera detection \cite{povazay_full-field_2006, bonin_vivo_2010}. This enables high acquisition speeds while maintaining sensitivity over depth, but comes at the cost of confocality and worse lateral resolution \cite{hillmann_aberration-free_2016}.

These challenges have been addressed outside of ophthalmology in reflection matrix imaging (RMI). Here, a sample is imaged using a full-field system under a set of different illuminations. The full dataset links system inputs and outputs, allowing the full scattering behavior of the system to be determined \cite{kang_high-resolution_2017, badon_distortion_2020, lambert_distortion_2020, bureau_three-dimensional_2023, balondrade_multi-spectral_2024}. Applying this technique to retinal imaging would open up unprecedented opportunities to determine aberrations objectively and correct them precisely, without requiring a wavefront sensor, guide star, or optimization of an image sharpness metric. Moreover, the various full-field images could be coherently combined in post-processing to synthesize a digital confocal retinal volume. This approach has been demonstrated in various settings, initially mostly at single depths using time-domain systems \cite{kang_high-resolution_2017, yoon_laser_2020, najar_harnessing_2024}, and more recently in 3D using Fourier-domain techniques \cite{balondrade_multi-spectral_2024}. However, \textit{in vivo} sample motion disrupts its standard implementation, and its effects on the acquired data and post-processing algorithms have not been studied in detail.

Here, we demonstrate digital confocal imaging of the \textit{in vivo} human retina using ultra-fast oblique-illumination full-field Fourier-domain OCT (FF-FD-OCT). By analyzing the effects of motion on oblique illumination data, we develop an iterative method to jointly estimate sample motion and aberrations. This enables aberration correction over depth and hundreds of isoplanatic patches covering a $5.5^\circ \times 5.5^\circ$ FOV, fully using over a million corrective degrees of freedom. Ultimately, we synthesize a digital confocal volume without the typical confocal sensitivity loss over depth and reshape its transfer function to improve the theoretical lateral resolution beyond conventional confocal OCT. Alternatively, incoherent averaging of the oblique illumination data reduces speckle contrast, but loses confocality \cite{iftimia_speckle_2003, zhao_angular_2020}. We demonstrate the technique in three subjects, clearly resolving cones at the center of the fovea and revealing structures such as Henle fibers, retinal ganglion cells (RGCs) and retinal pigment epithelial (RPE) cells using a 1.3-second measurement. %

\section{Results}\label{sec2}
\subsection*{Data acquisition}
The setup used to acquire the oblique illumination retinal OCT data is based on a FF-FD-OCT system in a Mach-Zehnder configuration (Supplement sec.~\ref{sec:supp_setup}, Fig.~\ref{fig:supp_setup}). Here, oblique illumination of the retina is achieved by illuminating a pair of galvanometric scanning mirrors in the sample arm with a collimated beam. The mirrors are imaged onto the retina using a 4f-system, with the eye constituting the second lens. This allows for the illumination angle to be changed while maintaining the illuminated area. The backscattered light from the retina is imaged onto a high-speed camera, where it interferes with light from the reference arm. This way, a large FOV is captured in parallel, enabling high acquisition speeds. Light is provided by a swept-laser source, with the camera acquiring interferograms at different wavelengths throughout the sweep. The acquired data are used to reconstruct a 3D volume.

We imaged the foveal region in three healthy subjects (aged 22, 25 and 29). The eye's pupil and beam position were monitored by the experimenter using a secondary camera, and were iteratively positioned for optimal alignment (Methods). No pupil-dilating eye drops were used. For each subject, 128 volumes were acquired in 1.3 seconds with the galvanometric mirrors positioned at different angles for each volume, forming a Fermat spiral pattern \cite{huang_optimization_2014} in the pupil plane. In addition, 128 volumes were acquired using on-axis illumination for Subject 1 for comparison with conventional FF-FD-OCT.

\subsection*{Optimization and digital confocality}
\begin{figure}[H]
    \centering
    \includegraphics[center]{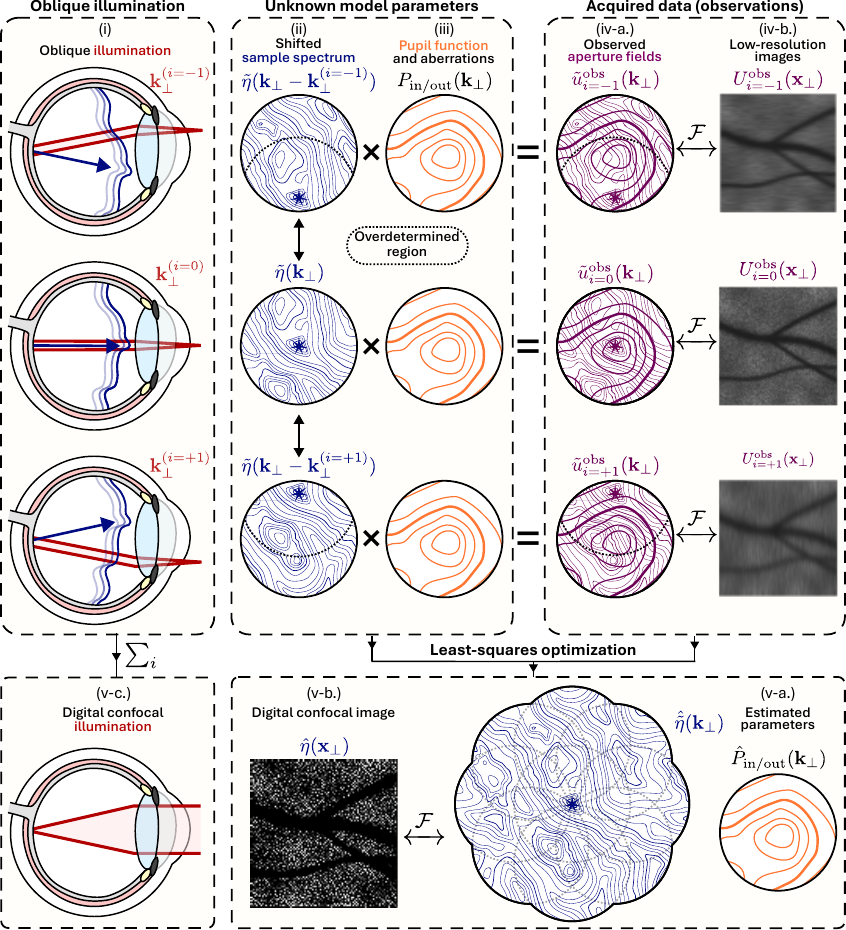}
    \caption{Schematic explaining the principle behind oblique illumination OCT. \textbf{(i)} The retina is illuminated at various illumination angles. \textbf{(ii)} The rotated illumination shifts the retina's spectrum in the pupil plane , \textbf{(iii)} where it is clipped and disturbed by the eye's pupil. \textbf{(iv)} The acquired aperture fields correspond to low-resolution images, but contain overdetermined information (dotted regions). \textbf{(v-a.)} A least-squares optimization recovers the pupil function and combines the aperture fields into a single larger aperture field, \textbf{(v-b.)} showing a corresponding high-resolution image. \textbf{(v-c)} Combining the aperture fields equivalently combines the illumination, producing a digital confocal illumination.}
    \label{fig:explainer}
\end{figure}

The acquired oblique illumination dataset can be used to determine aberrations and mimic a confocal system in post-processing. Intuitively, the different plane wave illuminations can be coherently combined to create a virtual point illumination on the retina, while the pixels in holographic reconstructions provide point detection. Together, these form a digital confocal pinhole that suppresses autocorrelation noise and out-of-focus and multiply-scattered light, while improving lateral resolution (Methods). Figure~\ref{fig:explainer} shows the principle behind separating sample scattering and aberrations, and creating the digital confocal image.

The retina is illuminated using plane waves at various (oblique) angles (Fig.~\ref{fig:explainer}-i, shown in red). This in turn rotates the backscattered field passing through the eye's pupil (blue arrow). In the Fourier plane, this results in a shift of the spatial frequencies of the retina's spectrum $\tilde{\eta}$ (Fig.~\ref{fig:explainer}-ii). Here, we write the Fourier transform of a function $F$ as $\tilde f$. Moreover, the eye's pupil physically clips the detected spatial frequencies in the Fourier plane, while simultaneously introducing aberrations contained in the pupil functions $P_{\text{in/out}}$ (Fig.~\ref{fig:explainer}-iii). The observed fields at the camera plane $U_i^{\text{obs}}$ are thus low-resolution and aberrated (iv-b.). We refer to the lateral Fourier transform of these fields as the aperture fields here, denoted by $\tilde{u}_i^{\text{obs}}$. These aperture fields thus contain a mix of sample and pupil information (Fig.~\ref{fig:explainer}-iv-a). However, this system is overdetermined, since the repeated measurements of the sample's spectrum are subject to different region of the pupil function (dotted region in (Fig.~\ref{fig:explainer}-ii and Fig.~\ref{fig:explainer}-iv-a). For each reconstructed depth, this redundancy allows us to separate sample information from aberrations by minimizing a least-squares loss function, formulated in the Fourier plane \cite{klooster_digital_2026}:
\begin{align}
    \hat P_\text{in}, \hat P_\text{out}, \hat{\tilde \eta} = \argmin_{P_\text{in}, P_\text{out}, \tilde \eta} \sum_i \sum_{\vec{k}_\perp} \left| \tilde{u}_i^{\text{obs}}(\vec k_\perp) - A \tilde{\eta}(\vec{k}_\perp-\vec{k}^{(i)}_\perp) P_{\text{in}}(\vec{k}^{(i)}_\perp) P_{\text{out}}(\vec{k}_\perp) \right|^2.
    \label{eq:loss_func}
\end{align}
Here, $\vec k$ is the Fourier-conjugate of the position vector $\vec x$, with $\vec k_\perp$ denoting its projection onto the $k_x,k_y$ plane. The $i^{\text{th}}$ illumination at angle $\theta_{x_i},\theta_{y_i}$ and wavenumber $k=\frac{2\pi}{\lambda}$ is denoted by the vector $\vec{k}^{(i)}=k \vec{\hat{k}}^{(i)} \equiv k (\sin{\theta_{x_i}}, \sin{\theta_{y_i}}, \hat k_z^{(i)})$. The acquired aperture fields function as observations for the single-scattering forward model. The model describes each aperture field in terms of a constant amplitude $A$, and an unknown shifted sample spectrum $\tilde \eta$, affected by unknown pupil functions $P_\text{in}$ and $P_\text{out}$. The pupil functions are written as
\begin{align}
    P_{\text{in/out}}(\vec{k}_\perp)=
    \begin{cases}
        \e^{\i \phi_{\text{in/out}}(\vec{k}_\perp)} & \text{for $|\vec k_\perp| < k \mathrm{NA}_{\text{in/out}}$ } \\
        0 & \text{otherwise, }
    \end{cases}
    \label{eq:pupil_function}
\end{align}
with $\phi_\text{in/out}$ the wavefront phase-error of the input and output aberration, and $\text{NA}_\text{in/out}$ the numerical aperture (NA) of the input and output pupils. The unknowns are determined via optimization (Methods). The final sample spectrum estimate $\hat{\tilde{\eta}}$ optimally combines all the measured aperture fields into a single larger aperture field, while using the estimated pupil functions to remove aberrations (Fig.~\ref{fig:explainer}-v-a.). This combination of fields creates the virtual point illumination and point detection described above (Fig.~\ref{fig:explainer}-v-c.). The corresponding retinal image is consequently aberration-free and shows improved resolution compared to the individual acquired images (Fig.~\ref{fig:explainer}-v-b.). Applying the optimization to smaller regions within the FOV creates a digital confocal image with a locally optimized confocal pinhole.

\subsubsection*{Aberration, motion and illumination interplay}
\begin{figure}[H]
    \centering
    \includegraphics[center]{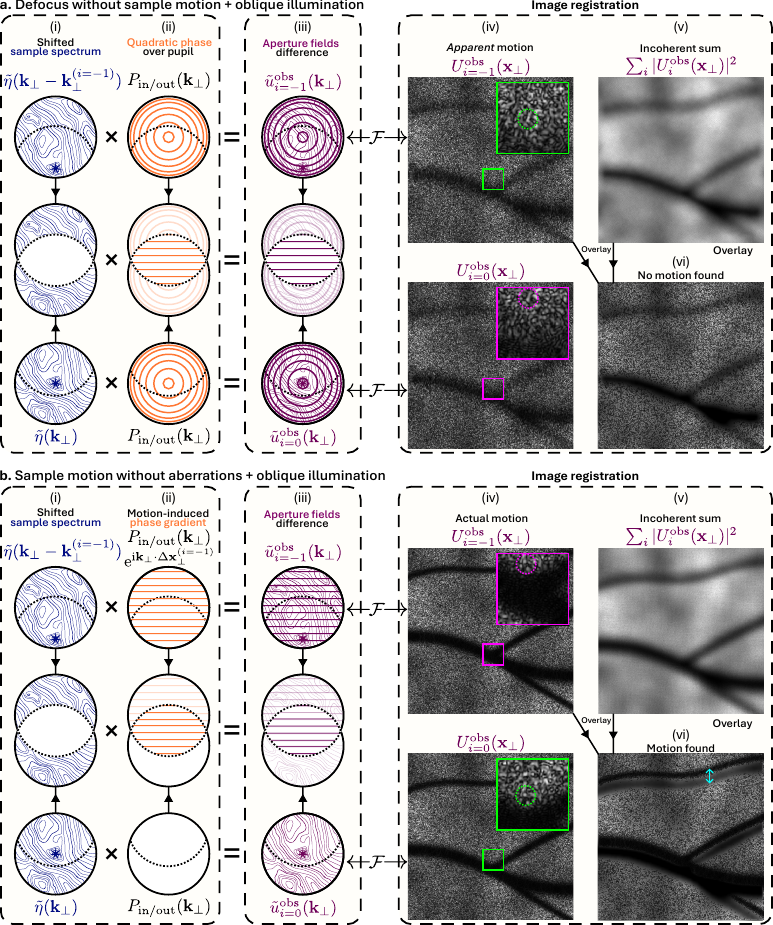}
    \caption{Schematic explaining the ambiguity between defocused images (\textbf{a.}) and lateral sample motion (\textbf{b.}) when using oblique illumination. Information about aberrations is contained in phase differences between aperture fields. When comparing two aperture fields (iii), sample information cancels (i), only revealing the difference between their pupil functions or relative motion (ii). Both a quadratic phase over the pupil function (\textbf{a}-ii) and relative motion (\textbf{b}-ii) produce a phase gradient. Comparing the individual images, the speckle pattern shifts similarly (iv) in both cases. Taking an incoherent average of either dataset reduces speckle contrast (v). Registering individual images to this average reveals actual sample motion (cyan arrow, vi).}
    \label{fig:motion_defocus}
\end{figure}

Lateral motion of the sample adds a different phase gradient to each aperture field. As a consequence for \textit{in vivo} retinal imaging, every aperture field effectively has its own unique pupil function, invalidating the model and making it unable to converge to the correct solution. Additionally, the model cannot be simply expanded by a parameter governing lateral motion. The key issue is illustrated in Fig.~\ref{fig:motion_defocus}, showing that a quadratic phase over the pupil function, as is the case for defocus and astigmatism, is indistinguishable from lateral motion during optimization. As a consequence the least-squares model has several solutions where defocus and astigmatism can be exchanged for lateral motion.

The optimization exploits differences between overlapping aperture fields, since these contain the redundant information that overdetermines the system. Fig.~\ref{fig:motion_defocus}a shows how comparing two defocused aperture fields produces a (phase) gradient in the overlapping region (Fig.~\ref{fig:motion_defocus}a-iii); the sample information is identical and cancels out (Fig.~\ref{fig:motion_defocus}a-i), such that we only see the difference between the shifted pupil functions (Fig.~\ref{fig:motion_defocus}a-ii). However, since sample motion is represented by a phase gradient in the pupil too (Fig.~\ref{fig:motion_defocus}b-ii), the comparison once again shows a gradient (Fig.~\ref{fig:motion_defocus}b-iii), the strength and direction of which depend on the relative motion. Comparing more pairs of aperture fields does not resolve this ambiguity. For a quadratic pupil phase, the phase gradient in each overlap depends linearly on the difference between the two illumination vectors. Therefore, lateral motion that cancels these gradients relative to a single reference aperture field also cancels them between every other pair. The converse does not hold; since sample motion gradients are independent of the illumination vector, they cannot generally be fully expressed in terms of defocus or astigmatism. The ability of lateral motion to absorb defocus and astigmatism leads to degenerate solutions (Methods), with the optimization consequently being unable to correct these modes (shown for retinal data in Supplement sec.~\ref{sec:supp_motion_aberrations}). Resolving this ambiguity therefore requires prior image registration.

However, the presence of a quadratic phase over the pupil in turn prevents a correct registration of images acquired under oblique illumination when using correlation-based approaches. Under defocus or astigmatism, changing the illumination angle shifts the speckle pattern, creating apparent sample motion that misleads a typical registration (Fig.~\ref{fig:motion_defocus}a-iv). This is ultimately caused by the same ambiguity regarding the origin of the phase gradients.

To overcome this problem, we registered all individual images to their incoherent sum. Incoherent summing reduces speckle contrast in either case (Fig.~\ref{fig:motion_defocus}a,b-v), so that registration of the individual images is no longer driven by the speckle shift. Instead, they effectively register to the average position of the underlying structure. In the case of aberrations without motion, the incoherent average creates a blurred structure that nevertheless appears stationary (Fig.~\ref{fig:motion_defocus}a-vi). In the case of lateral motion however, each individual image is displaced relative to the incoherent sum of all images (Fig.~\ref{fig:motion_defocus}b-vi), such that the image shift is correctly identified.

Retinal data naturally contains both motion and aberrations. We therefore alternate between the lateral motion correction and aberration correction several times (Methods), as neither is determined optimally while the other is still present.

\subsection*{Processing overview}
Processing starts with a reconstruction of the OCT signal and an axial registration of the volumes. A comprehensive overview is given in the Methods. The phase difference between oblique illumination aperture fields shows a unique depth-dependence, which we exploit to refocus all volumes over depth. Global aberrations (affecting the full FOV) and lateral motion are determined and corrected using the photoreceptor layers. Next, we perform a per-volume accommodation correction. When aberrations are weak, the oblique illumination dataset can be used to obtain an estimate of each aperture field's individual aberrations. These estimates are noisy, but still allow us to identify the change in defocus between volumes (Methods, Supplement sec.~\ref{sec:accommodation}). A non-rigid registration is performed to align all volumes. Finally, a global optimization using all volumes is performed at all depths, which produces an optimized digital confocal (ODC) volume. A subsequent local optimization creates an LODC volume.

\subsection*{Digital confocal photoreceptor mosaic}
\begin{figure}[tbp]
    \centering
    \includegraphics[center]{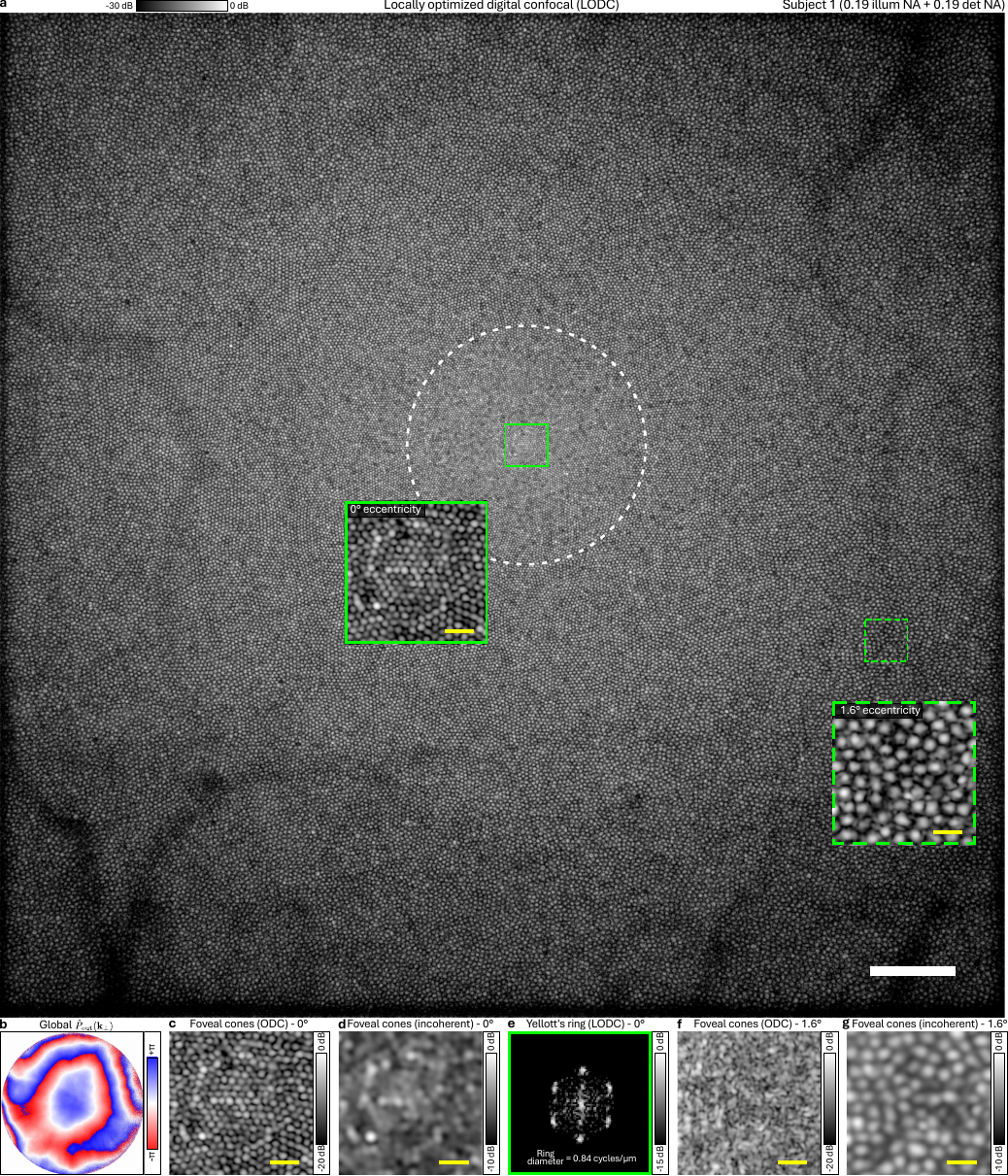}
    \caption{En face intensity projection from the IS/OS junction to the COST layer in Subject 1 over a $4.1^\circ \times 4.1^\circ$ FOV. \textbf{a.} Locally optimized digital confocal (LODC) image. Solid and dashed insets show cones at $0^\circ$  and $1.6^\circ$ eccentricity, respectively. \textbf{b.} Estimated global output aberration. \textbf{c,f.} $0^\circ$ and $1.6^\circ$ insets shown for optimized digital confocal (ODC) image. \textbf{d,g.} $0^\circ$  and $1.6^\circ$ insets shown for incoherent image. \textbf{e.} Power spectrum of LODC inset at $0^\circ$. White and yellow scale bars are $100$ µm and $10$ µm, respectively. Dashed ring has a $1^\circ$ diameter.}
    \label{fig:ISOS}
\end{figure}

Figure~\ref{fig:ISOS} shows an en face intensity projection from the inner segment/outer segment (IS/OS) to cone outer segment tips (COST) in Subject 1. This projection was obtained from LODC images, which were optimized at every depth over patches measuring $100 \times 100$ µm with \SI{25}{\um} overlap. The estimated (global) output aberrations are shown in Fig.~\ref{fig:ISOS}b. Foveal cones are visible over the full $4.1^\circ$ FOV, including the densely packed center ($0^\circ$ eccentricity) where they measure \SI{2.5}{\um} each and reveal their local hexagonal organization. Consequently, the corresponding power spectrum shows six points in place of a Yellott's ring \cite{yellott_spectral_1982}. From their spacing ($0.84$ cycles/µm diameter), the cone density is estimated to be $\numprint{150000} \; \text{cones}/\text{mm}^2$, consistent with literature \cite{zhang_variability_2015}. An incoherent average of the locally corrected data cannot resolve these central cones fully (Fig.~\ref{fig:ISOS}d). This confirms that the digital confocality truly improves lateral resolution in the retina. Further away, cones are revealed (Fig.~\ref{fig:ISOS}g), though at the cost of a \SI{10}{\dB} reduction in signal-to-noise ratio (SNR).

\subsection*{Local optimization}
\begin{figure}[H]
    \centering
    \includegraphics[center]{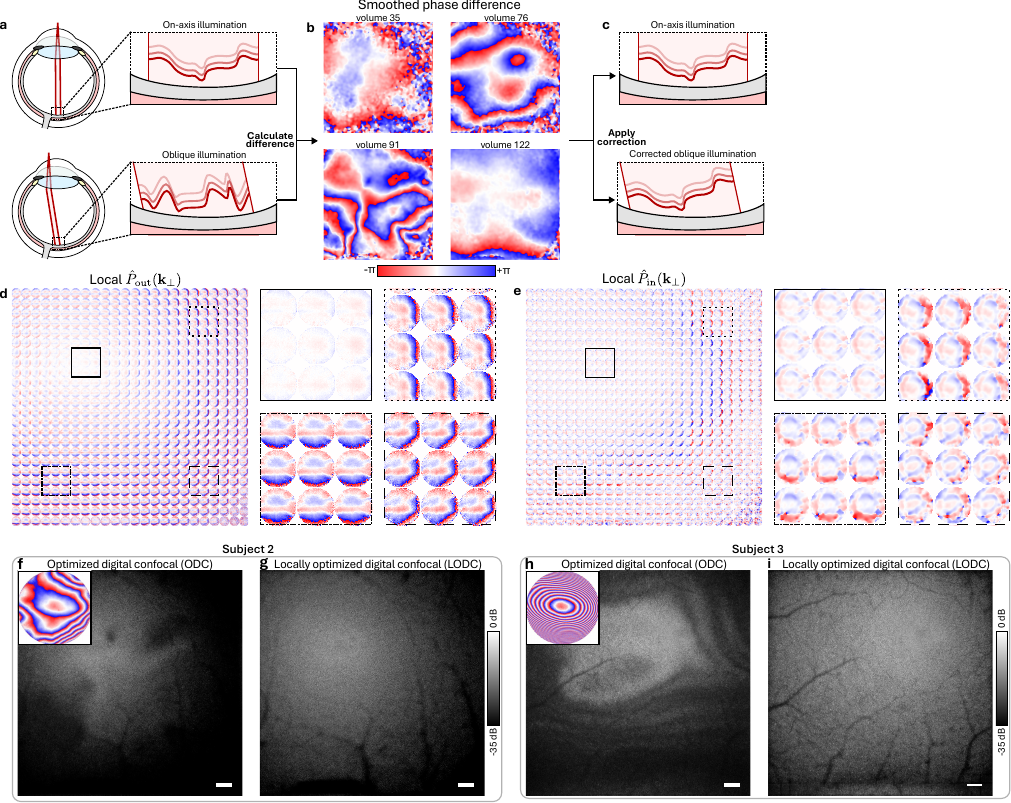}
    \caption{Local aberration correction. \textbf{a.} Schematic illustrating two volumes with different illumination wavefront distortions. \textbf{b.} Gaussian-smoothed phase corrections for various volumes, showing inter-volume variation. \textbf{c.} Wavefronts are in phase after correction. \textbf{d, e.} Local estimations of the output and input pupil functions. The input pupil is sampled sparsely and is therefore interpolated for visualization. \textbf{f,g.} Optimized digital confocal (ODC) and locally optimized digital confocal (LODC) images for subject 2. Top left inset shows global output aberrations. \textbf{h,i.} same as \textbf{f,g} for subject 3. Scale bars \SI{100}{\um}}
    \label{fig:local_aberrations}
\end{figure}

When performing only a global optimization, cones are resolved around the area of maximum illumination (which coincides with the center of the fovea, Fig.~\ref{fig:ISOS}c), but cannot be resolved further away (Fig.~\ref{fig:ISOS}f). This is predominantly caused by the variation in the phase error of the different illumination wavefronts, illustrated in Fig.~\ref{fig:local_aberrations}a, leading to destructive interference when summing the fields. We therefore phase match all oblique volumes to the on-axis volume (Methods). The phase corrections show significant variation between volumes (Fig.~\ref{fig:local_aberrations}b). A map of the average estimated local output aberrations from Subject 2 over the photoreceptor layers is shown in Fig.~\ref{fig:local_aberrations}d, showing a smooth transition between locally varying aberrations. The estimated local input aberrations (Fig.~\ref{fig:local_aberrations}e) show spatial variations similar to those of the local output aberrations. The residual difference is likely explained by the imperfect prior input correction. Figure~\ref{fig:local_aberrations}f-i shows for Subjects 2 and 3 that performing phase matching and local corrections restores homogeneous image quality over the large FOV. A more detailed view is shown in Supplement sec.~\ref{sec:supp_ISOS}.

\subsection*{Comparison to FF-FD-OCT and conventional CAO}
\begin{figure}[tbp]
    \centering
    \includegraphics[center]{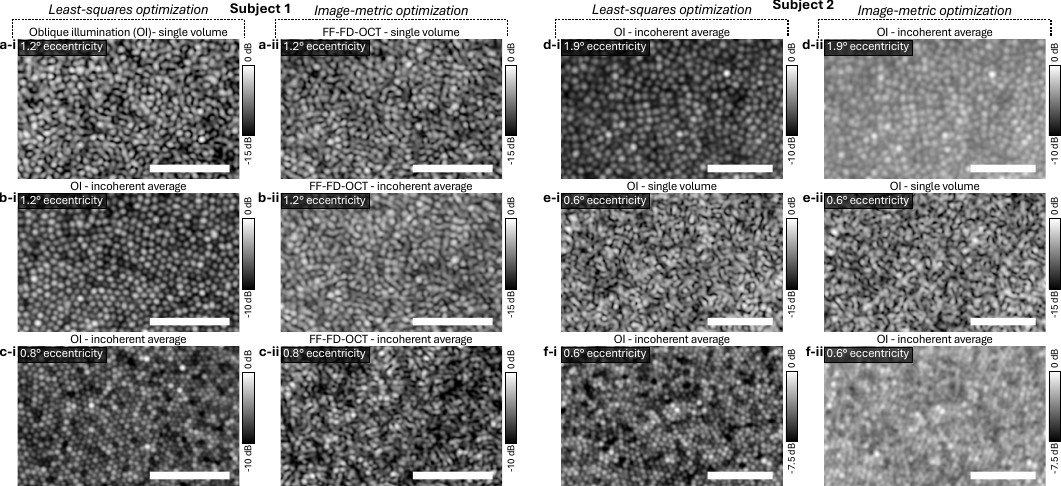}
    \caption{Comparison between FF-FD-OCT and oblique illumination (OI) OCT. First column: OI data corrected using least-squares optimization. Second column: FF-FD-OCT data corrected using image-metric optimization (conventional CAO). \textbf{a.} Single volume at $1.2^\circ$ eccentricity. \textbf{b,c.} Incoherent averages at $1.2^\circ$ and $0.8^\circ$ eccentricity, respectively, where OI more clearly reveals densely packed cones. Third column: OI data corrected using least-squares optimization. Fourth column: OI data corrected using image-metric optimization. \textbf{d,f.} Incoherent average of OI data at $1.9^\circ$ and $0.6^\circ$ eccentricity, respectively. Cones are better resolved and show better contrast when using least-squares optimization. \textbf{e.} Single volume at $0.6^\circ$ eccentricity. Cones appear speckly due to their high density. Scale bars are \SI{50}{\um}.}
    \label{fig:CAO}
\end{figure}
Figures~\ref{fig:CAO}a-c compare photoreceptor-layer projections from Subject 1, using conventional FF-FD-OCT data corrected with state-of-the-art CAO and oblique illumination (OI) data corrected with the proposed least-squares optimization. For CAO, we minimized the image metric $\Gamma(I) = \sum_{\vec x} I(\vec{x})^{\gamma}$ with $\gamma=0.55$ \cite{hillmann_aberration-free_2016}, first globally and subsequently locally.

We first compare single volumes from both datasets, using the on-axis ($\vec{k}^{(i)}_\perp=\vec{0}$) volume from the OI dataset (Fig.~\ref{fig:CAO}a-i,ii). Cones are visible in both cases, but are better resolved in the OI image (Fig.~\ref{fig:CAO}a-i). Incoherent averaging substantially improves cone visibility in the OI dataset (Fig.~\ref{fig:CAO}b-i), but yields only a marginal improvement in conventional FF-FD-OCT (Fig.~\ref{fig:CAO}b-ii), despite the identical NA. This can be understood by considering that the cones effectively produce partially developed speckle; while cones are not fully sub-resolution, their spacing is sufficiently close that their separability depends on their relative phase. Oblique illumination varies this phase relation for every volume, revealing different cones in different volumes, which become collectively visible after averaging. This effect becomes much more pronounced when moving closer to the center of the fovea (Figs.~\ref{fig:CAO}c-i,ii).

To compare the correction methods directly, we also applied conventional CAO to the OI dataset of Subject 2 (Figs.~\ref{fig:CAO}d-f), who showed more pronounced aberrations. Away from the fovea, both methods resolve the cones, although CAO shows reduced SNR (Fig.~\ref{fig:CAO}d-ii). Closer to the fovea, cones appear predominantly speckle-like in individual volumes (Fig.~\ref{fig:CAO}e-i,ii), making image-metric-based optimization challenging. Consequently, the incoherent average of the CAO-corrected volumes fails to fully resolve the cones (Fig.~\ref{fig:CAO}f-ii), whereas they remain visible after least-squares optimization (Fig.~\ref{fig:CAO}f-i). The CAO averages (Figs.~\ref{fig:CAO}d-ii,f-ii) also show lower contrast than the least-squares averages (Figs.~\ref{fig:CAO}d-i,f-i), consistent with poorer aberration correction and a consequently broader point-spread function (PSF). The conventional FF-FD-OCT average, however, retains higher contrast (Fig.~\ref{fig:CAO}b-ii). Here, speckle varies little between volumes, so averaging preserves the existing intensity fluctuations. This maintains contrast but does not improve cone visibility.

\begin{figure}[!tbp]
    \centering
    \includegraphics[center]{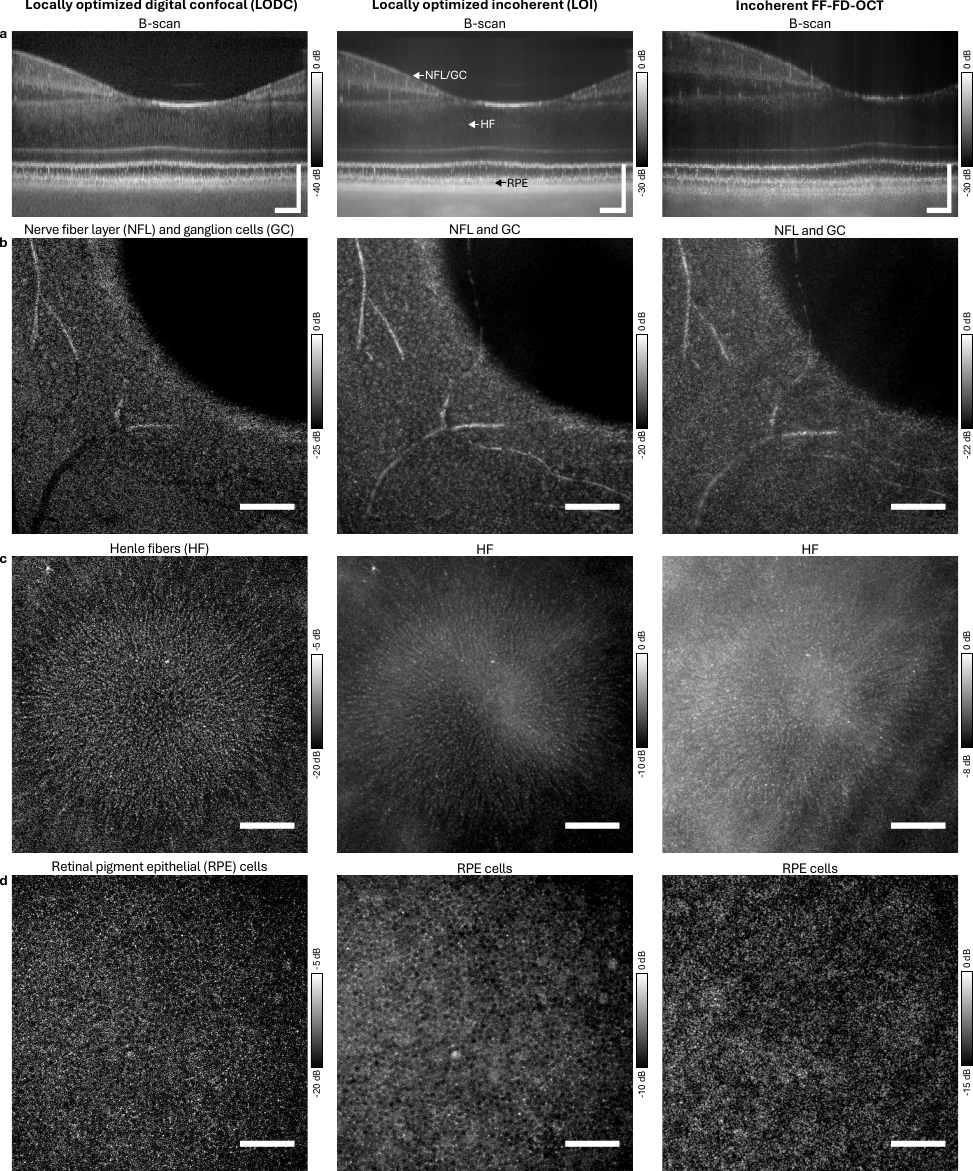}
    \caption{Comparison of coherent averaging (locally optimized digital confocal, first column) and incoherent averaging using oblique illumination data (second column) and conventional FF-FD-OCT data (third column). \textbf{a.} (Incoherent) average of 8 adjacent B-scans. \textbf{b-d.} Cropped en face images of nerve fiber layer (NFL) surrounded by retinal ganglion cells (RGC), Henle fibers (HF) and retinal pigment epithelium (RPE), respectively. Scale bars are \SI{100}{\um}.}
    \label{fig:comparison}
\end{figure}

\subsection*{Ganglion cells, Henle fibers and the RPE}
Figure~\ref{fig:comparison} compares digital confocal imaging and incoherent averaging of OI data from Subject 1 with conventional FF-FD-OCT, at different retinal layers. Figure~\ref{fig:comparison}a shows averages of 8 adjacent B-scans, faintly revealing Henle fibers in the OI dataset, while they are much less visible in the FF-FD-OCT data. Figure~\ref{fig:comparison}b shows the NFL surrounded by RGCs. The cells are most apparent in the locally optimized incoherent (LOI) image, where improved speckle suppression enhances contrast, although it does not yet reach the contrast of averaged AO images acquired over minutes \cite{liu_imaging_2017}. The LODC image also reveals RGCs and has higher SNR and smaller speckle, though without reducing speckle contrast. Similarly, Henle fibers (Fig.~\ref{fig:comparison}c) benefit from speckle reduction in the LOI image. The incoherent images contain a white haze, likely an artifact from the strong macular reflection above the fibers. The digital confocal filter suppresses this haze.

The strongest improvement in speckle suppression is observed in the retinal pigment epithelium (RPE) (Fig.~\ref{fig:comparison}d). RPE cells are not visible in the FF-FD-OCT data, but are clearly seen in the LOI image, likely due to stronger scattering causing faster speckle decorrelation when changing illuminations. The LODC image also resolves the cells at higher resolution and contrast, though with less speckle suppression. In the choroid, heavy multiple scattering prevents convergence of the optimization. There, the pupil functions have been replaced with those determined at the RPE.

\section{Discussion}
We have demonstrated digital confocal imaging of the human retina \textit{in vivo}, enabling beyond-confocal resolution in FF-FD-OCT. A registration method accounts for the coupled effects of motion, aberrations and changing illumination angles, allowing objective aberration estimation across depth and hundreds of isoplanatic patches, exploiting over a million degrees of freedom. This scale of correction is far beyond the capabilities of hardware AO and has not previously been demonstrated with CAO.

During the final stages of preparing this manuscript, Melt et al. independently demonstrated retinal matrix imaging in a preprint, imaging several degrees away from the fovea \cite{melt_high-resolution_2026}. In contrast to their approach, our understanding of the interplay between motion and aberrations enables digital confocal imaging without prior image-metric-based aberration correction using existing CAO. This allows us to fully exploit the available degrees of freedom in global aberration estimation. Using our approach, we resolved central foveal cones and demonstrated the robustness across three subjects.

Notably, digital confocal imaging can achieve higher lateral resolution than conventional confocal systems at the same NA (Supplementary Sec.~\ref{sec:transfer_function}). Hardware confocal systems have either cone-like or Gaussian transfer functions (depending on the filling factor), which suppress higher frequencies and broaden the PSF. In contrast, the digital confocal transfer function can be flattened, allowing the full-width at half maximum (FWHM) of the intensity PSF to be narrowed by $16\%$ from $\text{FWHM}_{\text{conf}} = 0.37 \frac{\lambda}{\text{NA}}$ to $\text{FWHM}_{\text{dig.conf.}} = 0.31 \frac{\lambda}{\text{NA}}$.

Compared to regular full-field OCT, the LODC images showed improved resolution and contrast, enabling us to resolve central foveal cones through undilated pupils at a moderate to high NA. Alternatively, incoherent averaging of the oblique illumination data improved speckle suppression, revealing otherwise-invisible RPE and RGCs in a 1.3-second acquisition.

Time-domain full-field OCT (TD-FF-OCT) can acquire large-FOV images and achieve confocality by using a spatially incoherent source \cite{xiao_vivo_2018}. However, imaging is restricted to a single depth and therefore local. Moreover, out-of-focus or otherwise aberrated light is lost due to the spatial coherence gate \cite{xiao_full-field_2016}, decreasing sensitivity. The same occurs in point-scanning systems due to the confocal pinhole \cite{pircher_review_2017}. In contrast, our setup acquires information from the full 3D volume in parallel. Moreover, aberrated signal is not lost during acquisition and fully contributes after aberration correction. The method also goes beyond previous demonstrations using structured illumination \cite{lai-tim_vivo_2025}, which do not provide imaging over depth, nor exploit the available information for aberration correction and enhancing confocality.

\backmatter

\noindent

\bibliography{sn-bibliography_formatted}

\section*{Methods}
\subsection*{Experimental setup}
The components used in the setup (Fig. \ref{fig:supp_setup}) were as follows: galvoscanner (ScannerMAX Saturn 9b), swept-laser source (SLDSources.com Broadsweeper BS-840-2-HP), high-speed camera (Phantom TMX 6410). Components were synchronized and triggered using an Arduino Giga R1 Wifi. Each volume was recorded using 600 frames at \SI{65}{\kHz} over a full sweep of the laser (\SI{880}{\nm} to \SI{805}{\nm}) at $768 \times 768$ pixels. Processing is performed on a computer with 128GB of RAM and an NVIDIA RTX 4090 (24GB VRAM) and takes 25 minutes from loading the data to the final locally optimized confocal volume.

\subsection*{Measurement protocol}
Retinal measurements were performed on three healthy subjects aged 22, 25 and 29 years. No pupil-dilating eye drops were used. A fixation target was used to minimize the subject's eye movements. To align a subject's eye with the optical system, the galvo mirrors were initially set to continuously scan a circular pattern. A secondary camera (Basler ace acA720-520um) was used to monitor the pupil and the position of the infrared illumination beam, visible through its corneal reflection. The subject was instructed to adjust their head position until the beam traced a circle centered on the pupil. The scanning radius was then increased to achieve the largest possible illumination angle without excessive clipping of the beam by the pupil. This radius defined the maximum illumination angle used during acquisition.

The axial position of the head was adjusted by the subject such that the perceived motion of the illuminated area on the retina was minimal during scanning, indicating that the galvo mirrors were conjugate to the retina. The experimenter subsequently adjusted the reference arm position, as well as the \SI{50}{\mm} lens before the beamsplitter in the reference arm such that the subject's pupil appeared sharp in the Fourier transform of the live camera image. These steps were repeated iteratively to optimize illumination quality. Acquisition was initiated by the experimenter when the subject's pupil appeared maximally dilated on the secondary camera.

All subjects volunteered to participate in the study and their written informed consent was obtained. The research received a Non-WMO declaration from the Medical Ethics Review Committee (METC) of the Amsterdam UMC. The beam diameter on the retina was \SI{1.6}{\mm} for all subjects. The maximal power at the corneal plane was \SI{3.5}{\mW} for Subject 1 and \SI{1.3}{\mW} for Subjects 2 and 3, which are all well below the maximum permissible exposure (MPE).

\subsection*{Processing pipeline}
The OCT signal reconstruction includes a background subtraction by Fourier filtering \cite{hillmann_common_2012} and subtraction of a mean raw volume \cite{hillmann_aberration-free_2016}, axial motion/dispersion correction \cite{hillmann_common_2012} and a resampling of the spectrum to linearize the laser sweep \cite{hillmann_using_2009}. All volumes are then sheared such that the IS/OS appears approximately straight in every B-scan, counteracting some of the natural tilting of the retina during the measurement. For each volume, this is achieved by taking the average intensity projections of the volume over the $x$- and $y$-axes, giving two averaged B-scans. We then find the position of the maximal intensities around the IS/OS junction for every A-line in these B-scans along $y$ and $x$, respectively, and fit a straight line through them. The two slopes determine the shear, which we compensate. The volumes are subsequently axially registered and aligned. Next, we identify and center the eye's pupil (visible in the lateral Fourier transform) for each volume, which drifts due to natural motion and shrinks due to light exposure (Supplement sec.~\ref{sec:pupil_detection}). To this end, we fit a disk of variable radius and center to the depth-averaged pupil of each volume. We subsequently determine the precise $\vec{k}^{(i)}_\perp$-values by performing an image registration on the aperture field's amplitudes $|\tilde{u}_i^{\text{obs}}|$ at the IS/OS junction, finding their relative shifts \cite{klooster_digital_2026}. This is required since the dynamic nature of the eye does not allow precise alignment or calibration (Supplement sec.~\ref{sec:kspace_registration}). All volumes are then refocused over depth using the aperture field overlap method described below. The method brings all depths to the same amount of defocus. An aberration correction estimated at any single depth can therefore be applied throughout the volume to bring all layers into focus.

Next, we determine lateral motion and global aberrations using the sixteen volumes closest to and including the on-axis illumination vector. This was found to be more robust at this stage than using all volumes due to variation in illumination quality between volumes leading to misregistration. For each layer of the photoreceptors, we first estimate and correct the lateral motion using the proposed method. The volumes are corrected using the average of these motion estimates for improved robustness. Next, we run the least-squares optimization over the same layers till the increase in the energy of $|\tilde \eta|^2$ is less than $0.01\%$ between iterations. Once again, all layers are corrected using the average of the estimated pupil functions to reduce phase noise. These two steps are repeated until the change in energy is less than $0.01\%$ after one iteration.

The estimated aberrations are used to correct all volumes, and the motion of the sixteen volumes is corrected. The remaining volumes are subsequently registered one by one to the incoherent average of the sixteen volumes, with each registered volume added to the incoherent average. The accommodation correction and a non-rigid registration are performed next. Lastly, input and output aberrations are determined and corrected at each depth individually, first globally and finally locally.

\subsection*{OCT signal and confocal volume}
Each oblique illumination induces a phase gradient $e^{\i \vec{k}^{(i)} \cdot\vec{x}}$ at every depth of the object. The scattered field from the object and reference at the camera plane are respectively given by
\begin{align}
    O(\vec{x}_\perp, \vec{k}^{(i)})
    &= P_{\text{in}}(\vec{k}^{(i)}_\perp) \tilde{p}_{\text{out}}(\vec{x_\perp}) *_{\vec x_\perp} A(k) A_O \int \eta(\vec{x'}) \
    \e^{\i \vec{k}^{(i)} \cdot \vec{x'}}\, \e^{\i k_z z'} \, \mathrm{d}z'\\
    \label{eq:object_arm}
    R(k) &= A(k) A_R \; \e^{\i k z_0} \text .
\end{align}
Here $|\vec k^{(i)}|=k$, $A(k)$ is the spectrum of the light source and $A_O$ and $A_R$ are the amplitudes of the object and reference wave fields, respectively. $z_0$ is the total distance of the reference arm to the camera. We further use the notations $k_z = \sqrt{k^2 - |\vec k_\perp|^2}$, $\vec x' = (x, y, z')$, and denote the lateral convolution with respect to $\vec x_\perp$ as $*_{\vec x_\perp}$.

Interferograms $I(\vec{x}_\perp, \vec{k}^{(i)}, k) \propto |O(\vec{x}_\perp, \vec{k}^{(i)}) + R(k)|^2$ are recorded as a function of the wave number $k$. OCT depth-reconstruction is achieved by performing a Fourier transform along the $k$-axis and isolating the signal term $OR^*$, while taking into account the phase difference between the oblique illumination on the sample and constant reference wave on the camera. At moderate NA, the reconstructed fields $U$ can be approximated as \cite{klooster_digital_2026}
\begin{align}
    U(\vec{x_\perp}, z, \vec{k}^{(i)}_\perp) &\approx P_{\text{in}}(\vec{k}^{(i)}_\perp) \tilde p_\text{out}(\vec x_\perp)e^{-i \vec{k}^{(i)}_\perp \cdot \vec{x}_\perp } *_{\vec x_\perp}  \tilde{s}(z) *_z \eta\left(\vec{x}_\perp, \frac{z}{2}\right) \text ,
\end{align}
where the axial PSF is given by $\tilde{s}$ and $*_z$ denotes the axial convolution. Taking the Fourier transform $\vec x_\perp \rightarrow \vec k_\perp$ yields the aperture fields $\tilde{u}$:
\begin{align}
    \tilde{u}(\vec{k}_\perp,z, \vec{k}^{(i)}_\perp)&=  P_{\text{in}}(\vec{k}^{(i)}_\perp) P_{\text{out}}(\vec{k}_\perp + \vec{k}^{(i)}_\perp) \tilde{s}(z) *_z \tilde{\eta}\left(\vec{k}_\perp, \frac{z}{2}\right) \text. \label{eq:u_rec}
\end{align}
 It should be noted that, in contrast to Eq.~\eqref{eq:u_rec}, the observed aperture fields from Eq.~\eqref{eq:loss_func} have undergone a coordinate transform such that the pupil function is stagnant and the scattering potential shifts.

A digital confocal volume is created by summing over the fields $U$:
\begin{align}
    U_{\text{Dig.Conf.}}(\vec{x}) &= \sum_{i} U(\vec{x}, \vec{k}^{(i)}_\perp)\\
    &\approx \tilde p_{\text{in}}(-\vec x_\perp) \tilde p_\text{out}(\vec x_\perp) *_{\vec x_\perp}  \tilde{s}(z) *_z \eta\left(\vec{x}_\perp, \frac{z}{2}\right) \text.
\end{align}
The PSF is now narrower due to the multiplication of the (virtual) input PSF created by the summation of illumination plane waves, and the output PSF, increasing lateral resolution. When aberrations are properly accounted for, the summation of the fields accumulates single-scattering signal while suppressing multiple-scattering and autocorrelation noise, effectively functioning as a digital confocal gate.

\subsection*{Optimization}
The unknown quantities of the loss function are estimated using an alternating least-squares procedure. At each iteration, two variables are held fixed while the objective function is minimized analytically with respect to the remaining variable by setting its corresponding gradient to zero. Cycling through $\tilde{\eta}(\vec{k}_\perp)$, $P_{\text{in}}(\vec{k}_\perp^{(i)})$, and $P_{\text{out}}(\vec{k}_\perp)$ yields the following update rules (which are identical to the closed-loop accumulation of single-scattering (CLASS) algorithm \cite{kang_high-resolution_2017}), where $j$ denotes the iteration index:
\begin{align}
    \tilde{\eta}_{j+1}(\vec{k}_{\perp}) &\leftarrow
    \dfrac{\sum\limits_i \tilde{u}_i^{\text{obs}}(\vec{k}_{\perp} + \vec{k}^{(i)}_{\perp}) \, P_{\text{in}, j}^*(\vec{k}^{(i)}_{\perp}) \, P_{\text{out}, j}^*(\vec{k}_{\perp} + \vec{k}^{(i)}_{\perp})}
    {A \sum\limits_i \left| P_{\text{in}, j}(\vec{k}^{(i)}_{\perp}) \right|^2 \, \left| P_{\text{out}, j}(\vec{k}_{\perp} + \vec{k}^{(i)}_{\perp}) \right|^2}
    \label{eq:est_eta} \\[15pt]
P_{\text{in}, j+1}(\vec{k}^{(i)}_{\perp}) &\leftarrow
    \dfrac{\sum\limits_{\vec{k}_{\perp}} \tilde{u}_i^{\text{obs}}(\vec{k}_{\perp}) \, P_{\text{out}, j}^*(\vec{k}_{\perp}) \, \tilde{\eta}_{j+1}^*(\vec{k}_{\perp} - \vec{k}^{(i)}_{\perp})}
    {A \sum\limits_{\vec{k}_{\perp}} \left| \tilde{\eta}_{j+1}(\vec{k}_{\perp} - \vec{k}^{(i)}_{\perp}) \right|^2 \, \left| P_{\text{out}, j}(\vec{k}_{\perp}) \right|^2}
    \label{eq:est_pin} \\[15pt]
P_{\text{out}, j+1}(\vec{k}_{\perp}) &\leftarrow
    \dfrac{\sum\limits_i \tilde{u}_i^{\text{obs}}(\vec{k}_{\perp}) \, P_{\text{in}, j+1}^*(\vec{k}^{(i)}_{\perp}) \, \tilde{\eta}_{j+1}^*(\vec{k}_{\perp} - \vec{k}^{(i)}_{\perp})}
    {A \sum\limits_i \left| \tilde{\eta}_{j+1}(\vec{k}_{\perp} - \vec{k}^{(i)}_{\perp}) \right|^2 \, \left| P_{\text{in}, j+1}(\vec{k}^{(i)}_{\perp}) \right|^2}
    \label{eq:est_pout}
\end{align}
It is critical to determine the input and output pupils separately due to axial motion and misalignment. The normalization in the denominator for $\tilde{\eta}_{j+1}$ governs the sharpness and apodization of the PSF, and is adapted to reduce sidebands (see Supplement sec.~\ref{sec:transfer_function}). This is only performed once at the end of the optimization, since omitting it during optimization provides a weighing of $\tilde \eta_{j+1}$ based on the number of aperture fields that cover each pixel, decreasing noise. For $P_{j+1,\text{in/out}}$ we calculate $\phi_{j+1,\text{in/out}} = \arg P_{j+1,\text{in/out}}$ after each iteration and then set $P_{\text{j+1,in/out}}$ according to Eq.~\eqref{eq:pupil_function}. The normalization thus has no influence there. $P_{j+1,\text{in}}$ and $P_{j+1,\text{out}}$ can only be determined up to a constant phase and gradient, since moving the illumination and detection points can be compensated by shifting the sample estimate accordingly. To improve stitching quality between isoplanatic patches, we center the center-of-mass of $|\hat{\tilde{p}}_{\text{in/out}}|^4$, and set the average phase of $P_{\text{in/out}}$ to zero.

\subsection*{Degenerate solutions}
Including lateral motion as an additional parameter in the least-squares model introduces degenerate solutions. By a simple coordinate transformation and introducing a term accommodating lateral bulk motion, the loss used in Eq.~\eqref{eq:loss_func} can be written as
\begin{align}
    L = \sum_i \sum_{\vec{k}'_\perp} \left| \tilde{u}_i^{\text{obs}}(\vec k'_\perp  +
    \vec k^{(i)}_\perp) - A \tilde{\eta}(\vec{k}'_\perp) \e^{\i \vec{k}'_\perp \cdot \Delta \vec{x}^{(i)}_\perp} P_{\text{in}}(\vec{k}^{(i)}_\perp) P_{\text{out}}(\vec{k}'_\perp + \vec{k}^{(i)}_\perp) \right|^2,
\end{align}
with $\vec k'_\perp = \vec k_\perp - \vec k^{(i)}_\perp$. In this form, it becomes clear that $L$ is invariant under the following transformation:
\begin{align}
    P_\text{out}(\vec k_\perp) &\to P_\text{out}(\vec k_\perp)\,
        \exp\left(\i\, \vec k_\perp^T \mathbf{Q} \vec k_\perp\right), \\
    P_\text{in}\left(\vec k^{(i)}_\perp\right) &\to P_\text{in}\left(\vec k^{(i)}_\perp\right)
        \exp\left(-\i\, \vec k^{(i)T}_\perp \mathbf{Q} \vec k^{(i)}_\perp\right), \\
    \tilde\eta(\vec k'_\perp) &\to \tilde\eta(\vec k'_\perp)\,
        \exp\left(-\i\, \vec k'^T_\perp \mathbf{Q} \vec k'_\perp\right), \\
    \Delta \vec x_\perp^{(i)} &\to \Delta \vec x_\perp^{(i)} -2\mathbf{Q} \vec k^{(i)}_\perp,
\end{align}
for any real symmetric $2\times 2$ matrix $\mathbf{Q}$.

While the quadratic phase terms can be interpreted as defocus or astigmatism terms in the pupil functions and the reconstructed sample $\eta$, they cannot be distinguished from lateral motion by $-2\mathbf{Q} \vec k_\perp^{(i)}$ of measurement $i$. Lateral motion and defocus/astigmatism therefore cannot be uniquely distinguished.

\subsection*{Refocusing over depth}
To determine and correct the depth dependent defocus, we take two volumes with illumination vectors $\vec k_\perp^{(i)}$ and $\vec k_\perp^{(j)}$, and we cross-correlate their fields at two retinal depths, the IS/OS at depth $z_0$ and the nerve fiber layer at depth $z_0 + \Delta z$. The maximum of the cross-correlation of two complex fields $U_i$ with overlapping spectra in $\vec k_\perp$-space will be a combination of lateral motion, defocus, and aberrations. By subsequently cross-correlating the resulting correlation functions, the depth-independent parts cancel, i.e., bulk motion, overall defocus, and aberrations, and determining its maximum reveals the depth-dependent component of the defocus. For a depth-dependent defocus given by the transfer function $\exp[-\i \alpha z |\vec k_\perp|^2]$ that assumes a linear dependence of defocus on depth $z$,  we can determine the slope $\alpha$ by
\begin{align}
    2 \alpha \Delta z (\vec k_\bot^{(i)} - \vec k_\bot^{(j)}) &= \argmax_{\vec x_\perp} \Bigl|\mathcal{F}_{\vec k_\perp \rightarrow \vec x_\perp}\Bigl\{\left[\tilde{u}^{\text{obs}}_i(\vec k_\perp+\vec k^{(i)}_\perp,z_0)\tilde{u}_j^{*\text{obs}}(\vec k_\perp+\vec{k}^{(j)}_\perp,z_0)\right] \nonumber \\
    &\qquad \times \left[\tilde{u}^{\text{obs}}_i(\vec k_\perp+\vec k^{(i)}_\perp,z_0+\Delta z) \tilde{u}_j^{*\text{obs}}(\vec k_\perp+\vec k^{(j)}_\perp,z_0+\Delta z)\right]^*\Bigr\} \Bigr|^2 \text.
\end{align}
After refocusing, all depths show the same amount of defocus. A subsequent determination of global aberrations (including defocus) at any layer is then immediately applicable to all layers.

\subsection*{Accommodation correction}
After correcting global aberrations and lateral motion for all volumes, we correct a residual per-volume defocus to account for changes in ocular accommodation during acquisition. To this end, we maximize the cross-correlation peak between the corrected fields $U^{\text{obs}}_i$ and the estimate of the sample spectrum $\hat \eta$. This exploits the fact that $\hat \eta$ is less aberrated than $U^{\text{obs}}_i$ due to the illumination PSF suppressing sidelobes of the detection PSF \cite{klooster_digital_2026}. Consequently, correcting the residual defocus of $U_i^{\text{obs}}$ increases its correlation with $\hat\eta$. We perform a grid search using 200 quadratic wavefronts corresponding to between \SI{-40}{\um} and \SI{+40}{\um} propagation. For each volume, we select the quadratic wavefront that yields the strongest cross-correlation peak. The location of the peak corresponds to a residual lateral displacement. We then redetermine $\hat \eta$ using the corrected fields and repeat the procedure until the determined defocus corresponds to less than \SI{2}{\um} propagation for each volume. Correlations are calculated for all photoreceptor layers and averaged before determining the peak value and location. An example of the wavefronts that the quadratic phases are trialed on, as well as the determined accommodation, can be found in Supplement sec.~\ref{sec:accommodation}.

\subsection*{Phase matching oblique illumination data}
Before performing the final local optimization, the volumes are first phase-matched. This corrects for variations in illumination beam wavefront and effectively performs a local correction of input aberrations.  When comparing phases of enfaces belonging to any two oblique volumes, the corresponding aperture fields need to be masked such that only overlapping information is used, since non-overlapping parts disturb the phase comparison. For two fields $U_i$ and $U_j$, the mask is defined in their Fourier domain by
\begin{align}
    M_{ij}(\vec{k}_\perp) =
    \begin{cases}
        1, & |\vec{k}_\perp+\vec{k}^{(i)}_\perp| \leq k\,\mathrm{NA} \;\text{ and }\; |\vec{k}_\perp+\vec{k}^{(j)}_\perp| \leq k\,\mathrm{NA},\\
        0, & \text{otherwise}.
    \end{cases}
\end{align}
In addition, the underlying aperture fields need to be aligned to apply the mask correctly and remove the illumination gradients on the fields. The phase difference $\Delta \phi_{i,j}$ between the two fields is calculated using
\begin{align}
    \Delta \phi_{i,j}(\vec x_\perp) =& \arg \left[ \mathcal{F}^{-1}_{\vec k_\perp \rightarrow \vec x_\perp} \Big\{
      \tilde{u}^{\text{obs}}_i(\vec k_\perp + \vec k^{(i)}_\perp) M_{ij}(\vec k_\perp) \right\} \\
      &\quad \times
     \mathcal{F}^{-1}_{\vec k_\perp \rightarrow \vec x_\perp} \left\{ \tilde{u}^{\text{obs}}_j(\vec k_\perp + \vec k^{(j)}_\perp) M_{ij}(\vec k_\perp) \right\}^*   \Big] \text .
\end{align}
We compare all volumes to the on-axis volume since it has maximal aperture field overlap with all other volumes. In practice, we calculate the complex phase difference at each photoreceptor layer, average the results and apply Gaussian smoothing with a kernel FWHM of 12 pixels, before taking the argument.

\section*{Funding}
This work was supported by the Dutch Research Council (NWO) under grants OCENW.M.22.087 and OCENW.M.23.316 and by the European Research Council (ERC) under grant agreement No.\,101170453 (FunMicroRetina).

Funded by the European Union. Views and opinions expressed are however those of the author(s) only and do not necessarily reflect those of the European Union or the European Research Council Executive Agency. Neither the European Union nor the granting authority can be held responsible for them.

For the purpose of open access, the authors have applied a CC BY 4.0 public copyright licence to any Author Accepted Manuscript version arising from this submission.

\section*{Acknowledgments}
We are grateful to ASML for lending us the high-speed camera and Johannes F.~de Boer for useful discussions.

\section*{Competing interests}
The authors declare no competing interests.

\section*{Author contributions}
D.H. initiated and supervised the project. N.P.K. built the experimental setup, acquired data and developed and performed data post-processing. N.P.K. and D.H. conceived of the main post-processing methods. F.Z. and S.A.T. aided in code development and data acquisition. U.N. partook in theoretical discussions of the methods. N.P.K. and D.H. wrote the paper. In addition to the aforementioned authors, S.E. and J.R.H. discussed and provided feedback on the paper. All authors reviewed and approved the manuscript.

\setcounter{figure}{0}
\renewcommand{\thefigure}{S\arabic{figure}}
\renewcommand{\theHfigure}{supp.\arabic{figure}}
\setcounter{section}{0}
\renewcommand{\thesection}{S\arabic{section}}
\renewcommand{\theHsection}{supp.\arabic{section}}

\newpage
\section*{Supplement}
\section{Experimental setup}\label{sec:supp_setup}
\begin{figure}[htpb]
    \centering
    \includegraphics[center]{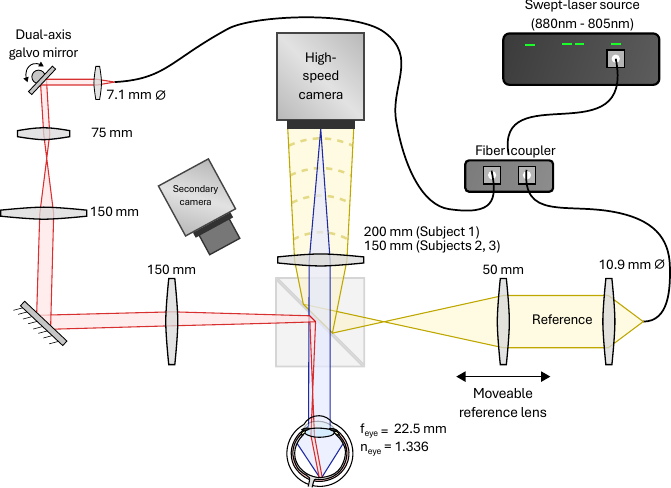}
    \caption{Schematic of the high-speed oblique illumination FF-FD-OCT system used for retinal imaging. A pair of galvo-mirrors is imaged onto the retina, allowing a change in illumination angle while maintaining the illumination spot. The lens in the reference arm induces a quadratic phase on the camera, such that the pupil plane of the acquired data coincides with the eye's pupil. Beam diameters out of the collimators are indicated, as well as focal lengths of the achromatic lenses.}
    \label{fig:supp_setup}
\end{figure}
Figure~\ref{fig:supp_setup} shows the high-speed oblique illumination FF-FD-OCT setup. Light from the laser is sent into a fiber coupler and split into reference and sample arm. In the sample arm the light is collimated and illuminates galvo scanners that are imaged onto the retina. The backscattered light is imaged onto a camera, where it interferes with the reference. In the reference arm the light is collimated and a \SI{50}{\mm} lens can be moved to induce a quadratic phase on the camera where it interferes with the sample light. The quadratic phase effectively propagates the Fourier transform of the acquired field, allowing it to coincide with the subject's pupil, optimizing the sampling in this case. A small secondary camera was used to monitor the lateral position of the subject's pupil for optimal alignment with the scanning of the pupil plane. Subject 1 showed a larger pupil, which required a larger magnification to increase sampling bandwidth and prevent aliasing. Magnification was changed by switching the \SI{150}{\mm} lens in front of the camera used for Subjects 2 and 3 to a \SI{200}{\mm} lens.

\section{Digital confocal coherent transfer function}\label{sec:transfer_function}
\begin{figure}[htpb]
    \centering
    \includegraphics[center]{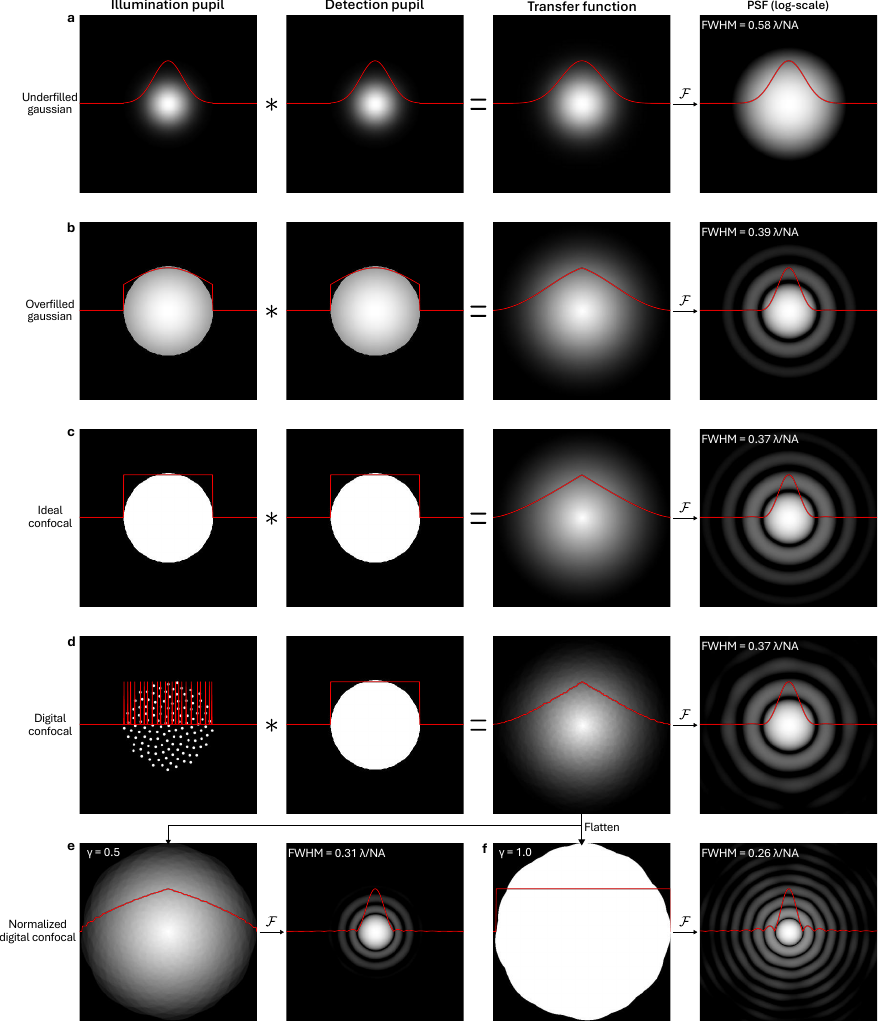}
    \caption{Comparison of simulated input pupils, output pupils, coherent transfer functions (CTFs) and PSFs of different systems. \textbf{a-d.} Underfilled Gaussian, overfilled Gaussian, ideal confocal and digital confocal, respectively. \textbf{e,f.} Normalized digital confocal CTF increases resolution, shown for $\gamma=0.5$ and $\gamma=1.0$, respectively. PSF shown on log-scale. 1D-profile along central axis shown in red.}
    \label{fig:tf_comparison}
\end{figure}
Figure~\ref{fig:tf_comparison} shows a comparison of coherent transfer functions (CTF) of different systems. Real confocal systems have a Gaussian illumination and detection filling the illumination and detection pupil. If the pupil is underfilled, the transfer function and PSF appear Gaussian (Fig.~\ref{fig:tf_comparison}a). If overfilled, the transfer function becomes wider and the PSF sharper (Fig.~\ref{fig:tf_comparison}b), though at the cost of increased sidebands and loss of light and sensitivity. At a Gaussian beam diameter to pupil diameter ratio of 2, over 60\% of power is lost (-4dB) \cite{urey_spot_2004}. An ideal confocal system has uniformly filled pupils (Fig.~\ref{fig:tf_comparison}c). The corresponding CTF is cone-like, and the PSF is a perfect squared Airy-disk.

A digital confocal system performs a scan of the input pupil using, as in the accompanying paper, a Fermat spiral (Fig.~\ref{fig:tf_comparison}d). The corresponding CTF and PSF closely resemble those of an ideal confocal system, with some variation in the sidebands. However, the cone-like CTF effectively apodizes the PSF. CAO allows us to weigh the CTF differently, meaning a top-hat transfer function can be created instead when fully normalized (Fig.~\ref{fig:tf_comparison}f). Whereas the confocal amplitude PSF is described by $\propto \frac{[2 J_1(r_\perp)]^2}{r_\perp^2}$, this digital confocal PSF is given by $\propto \frac{2 J_1(2 r_\perp)}{2r_\perp}$, with $J_1$ the Bessel function of the first kind of order 1 and $r_\perp \equiv \frac{2 \pi \text{NA}}{\lambda}|\vec x_\perp|$ \cite{webb_confocal_1996}. This reduces the full-width at half maximum (FWHM) by $30\%$. While in principle the same would also be possible with a scanning confocal system, it requires phase stability of the data making it challenging for retinal imaging.

\begin{figure}[H]
    \centering
    \includegraphics[center]{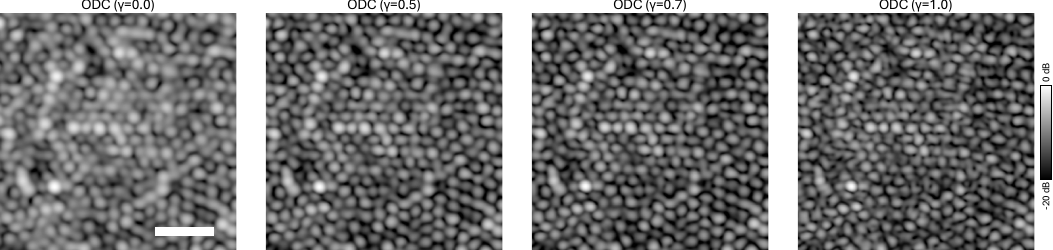}
    \caption{ODC image of fovea at different levels of apodization or flattening of the CTF. Scale bar is \SI{10}{\um}}
    \label{fig:apodization}
\end{figure}

The weights applied to the digital confocal aperture field are given by
\begin{align}
    \text{weights}(\vec k_\perp) = \left[\frac{1}{\sum_i M(\vec k_\perp + \vec k^{(i)}_\perp)}\right]^\gamma \text,
\end{align}
inside the confocal aperture field, and $0$ outside, and with $M$ a mask covering the aperture:
\begin{align}
    M(\vec{k}_\perp) =
    \begin{cases}
        1, & |\vec{k}_\perp| \leq k\,\mathrm{NA}\\
        0, & \text{otherwise}.
    \end{cases}
\end{align}
$\gamma$ is a constant that we introduce to control the effective amount of flattening. For retinal data, completely flattening the CTF was found to be too aggressive due to the increased sidelobes and noise. At $\gamma=0$, the CTF is unaffected, i.e., the PSF is effectively apodized as in a conventional confocal system, whereas at $\gamma=1$ the CTF becomes flat. This is the factor suggested by the optimization of $\tilde \eta_{j+1}$ (Eq.~\eqref{eq:est_eta}), whose estimate of $\tilde \eta$ is theoretically most accurate if the CTF is flat. Figure~\ref{fig:apodization} shows the ODC fovea crop (as seen in Fig.~\ref{fig:ISOS}) for several values of $\gamma$. Artifacts increase notably and image quality suffers at $\gamma = 1.0$. For the images in the accompanying paper $\gamma = 0.5$ was used (Fig.~\ref{fig:tf_comparison}e).

\section{Motion and estimated aberrations}\label{sec:supp_motion_aberrations}
\begin{figure}[H]
    \centering
    \includegraphics[center]{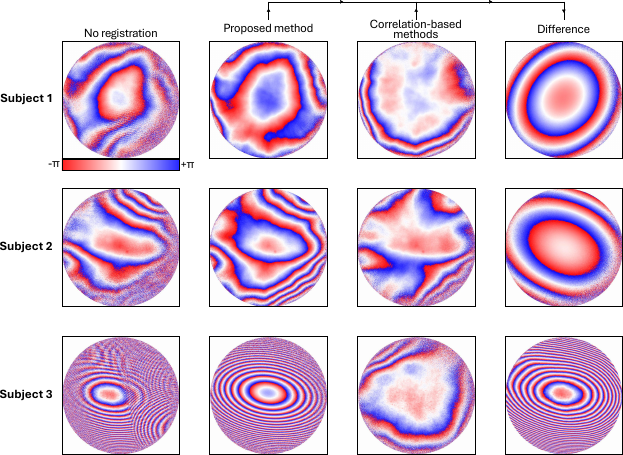}
    \caption{Effect of image registration on the estimated output aberrations for the three subjects.}
    \label{fig:supp_motion_aberrations}
\end{figure}

Fig.~\ref{fig:supp_motion_aberrations} shows the effect of motion on the estimated output aberrations using 16 volumes. Without registration, aberrations are incorrectly estimated and noisy due to inconsistent pupil information. The extent of this effect depends on the number of volumes used, with fewer volumes worsening the effect. Performing a correlation-based registration prior to the aberration correction reduces noise but still produces incorrect estimates. Compared to our proposed method, these aberrations are correct up to defocus and astigmatism, in agreement with theory.

\section{Pupil detection}\label{sec:pupil_detection}
\begin{figure}[H]
    \centering
    \includegraphics[center]{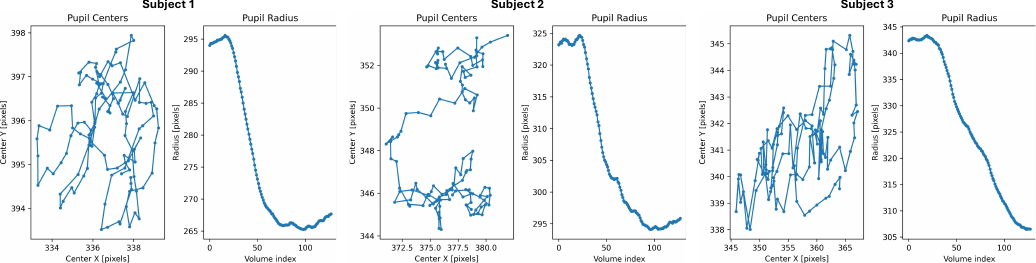}
    \caption{Center location and radius of pupil as determined through fitting for three subjects.}
    \label{fig:Pupil}
\end{figure}

Fig.~\ref{fig:Pupil} shows the determined center location and radius of the pupils of each volume for the three subjects. The lack of droplets caused the pupils of all subjects to contract during the measurement, resulting in about a $10\%$ loss in NA between the first and final volume. All aperture fields were cut to the size of the final aperture (belonging to $\vec k^{(i)}_\perp=0$). Note that not centering the pupils would apply the aberration correction to the wrong $\vec k_\perp$-values for different volumes.

\section{\texorpdfstring{$\vec{k}^{(i)}_\perp$}{kin}-registration}\label{sec:kspace_registration}
\begin{figure}[H]
    \centering
    \includegraphics[center]{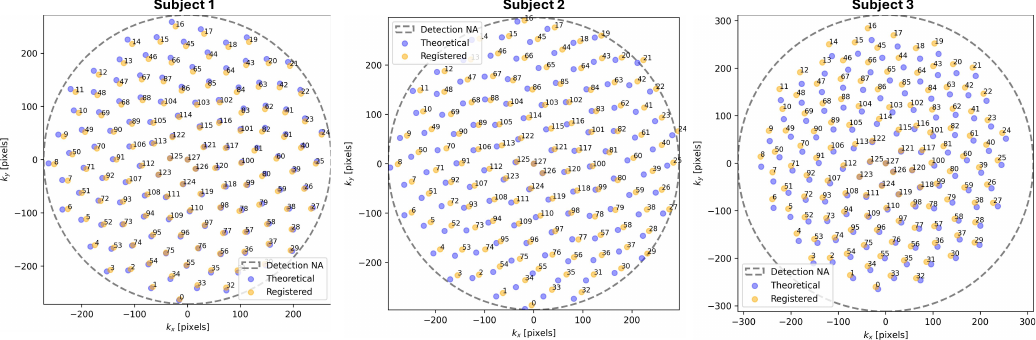}
    \caption{Deviation between registered and theoretical values for $\vec k^{(i)}_\perp$ for the three subjects.}
    \label{fig:kspace_registration}
\end{figure}

Correctly determining the values of the illumination vectors $\vec{k}^{(i)}$ is essential for optimizing image quality. We have described the procedure previously \cite{klooster_digital_2026}. For retinal imaging, the deviations were found to be substantial for all three subjects (Fig.~\ref{fig:kspace_registration}), and the confocal filter was almost completely ineffective when using the theoretical $\vec{k}^{(i)}$-values based on acquisition parameters.

\section{Accommodation correction}\label{sec:accommodation}
\begin{figure}[H]
    \centering
    \includegraphics[center]{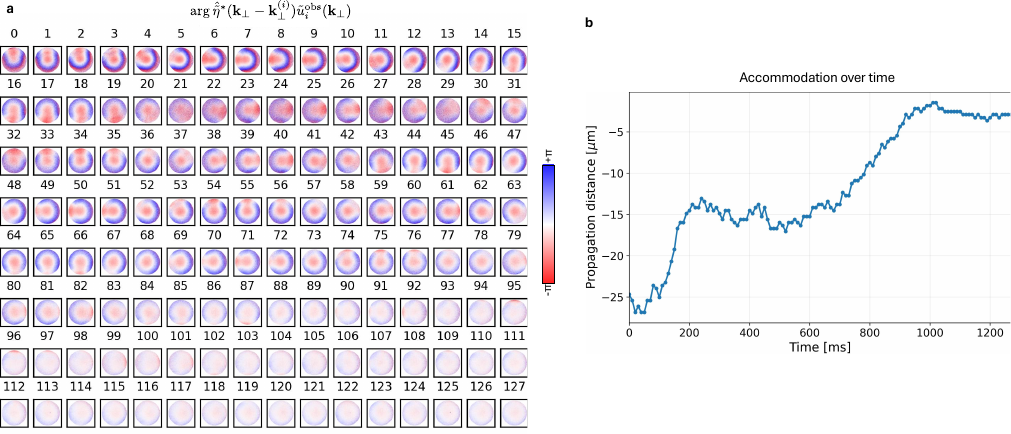}
    \caption{\textbf{a.} Phase differences of the aberration-corrected aperture fields with respect to the estimate of the sample spectrum $\hat{ \tilde \eta}$, used for calculating the cross-correlation to estimate accommodation. \textbf{b.} Determined defocus per volume, converted to a physical propagation distance and plotted over time. Data are from Subject 1.}
    \label{fig:accommodation}
\end{figure}

Fig.~\ref{fig:accommodation}a shows the phase of the Fourier transform of the cross-correlation of the aberration-corrected fields $U_i^{\text{obs}}$ and $\hat \eta$ during the first iteration (averaged over the photoreceptor layers). The grid-search of quadratic phases is applied to these wavefronts; the appropriate quadratic phase flattens the phase and thus maximizes the correlation peak. Note how the last sixteen volumes are nearly aberration-free since these were originally used to determine the aberrations, and used to correct all volumes. A residual defocus can clearly be seen in the first volumes. Figure~\ref{fig:accommodation}b shows the accumulated defocus values for each volume that maximized the correlation after convergence. The defocus has been converted to a physical propagation distance.

\section{Photoreceptor mosaic for three subjects}\label{sec:supp_ISOS}
\begin{figure}[H]
    \centering
    \includegraphics[center]{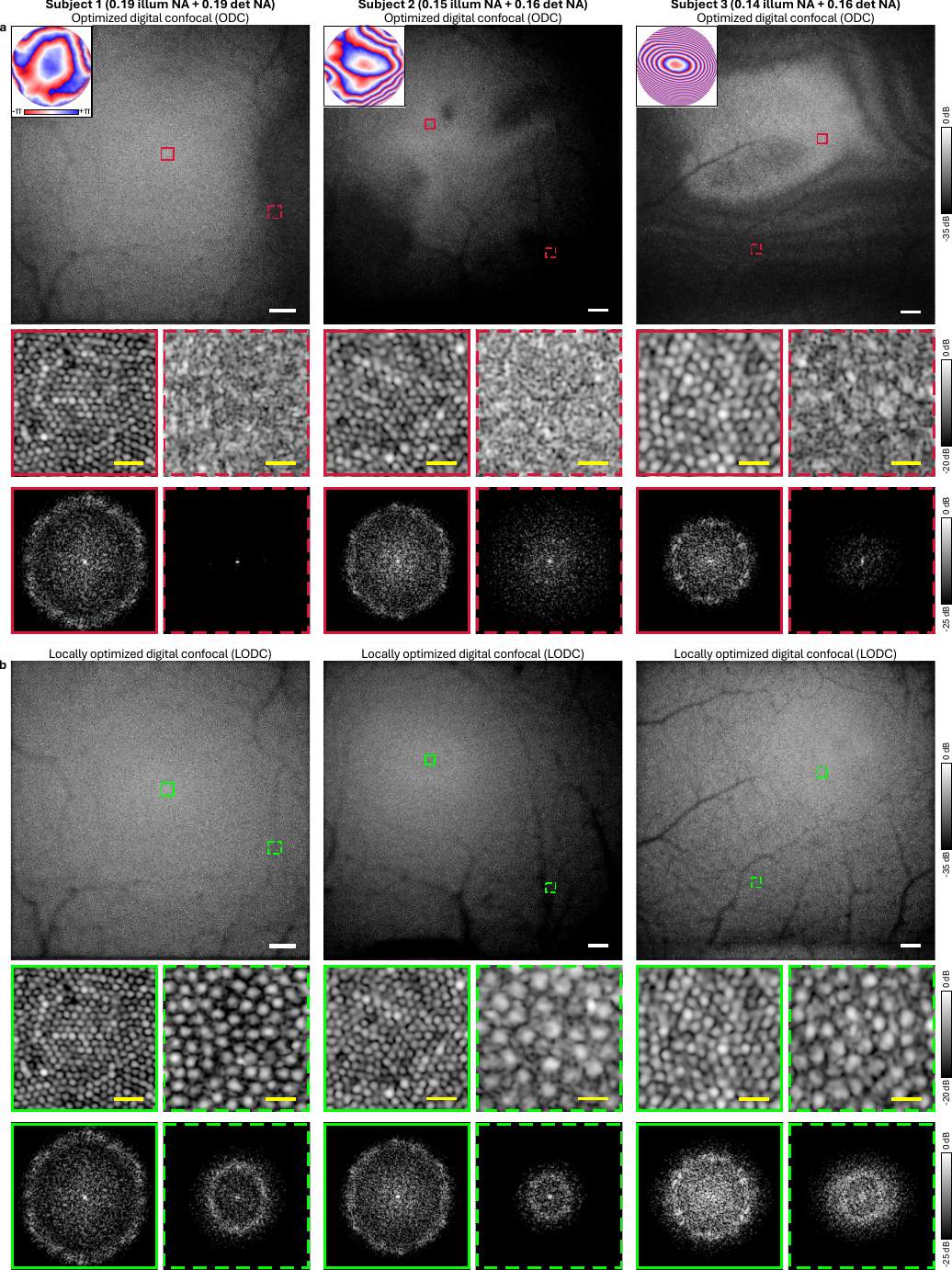}
    \caption{En face intensity projection from the IS/OS junction to the COST layer in three subjects up to a $5.5^\circ \times 5.5^\circ$ FOV. \textbf{a.} Globally optimized digital confocal (ODC) image. Top-left inset shows global output aberrations. \textbf{b.} Locally optimized digital confocal (LODC) image. Solid insets show foveal cones at $0^\circ$ eccentricity for Subjects 1 and 2, and at $0.6^\circ$ for Subject 3. Cones at various larger eccentricities shown in dashed insets. Power spectrum (Yellott's rings) underneath insets, taken over patches measuring $200 \times 200$ µm at the location of the corresponding insets. White and yellow scale bars are $100$ µm and $10$ µm, respectively.}
    \label{fig:supp_ISOS}
\end{figure}

Fig.~\ref{fig:supp_ISOS} shows an en face intensity projection from the IS/OS junction to cone outer segment tips (COST) in three healthy subjects. Fig.~\ref{fig:supp_ISOS}a shows the results using optimized digital confocal (ODC) images, with the estimated global output aberration displayed in the top left inset. Subject 3 did not wear glasses during the measurement, resulting in strong astigmatism and defocus. Cones are clearly resolved around the center of the illumination near the fovea for all subjects (solid red inset), but are invisible farther away (dashed red inset). A subsequent local optimization over patches measuring around $100 \times 100$ µm and \SI{25}{\um} overlap restores the local focussing and detection quality of the digital confocal system, revealing cones over the entire FOV (Fig.~\ref{fig:supp_ISOS}b) and improving the visibility of Yellott's rings. Yellott's rings were generated by calculating the power-spectrum over areas measuring $200 \times 200$ µm at the location of the insets. Note that in the accompanying paper, the power-spectrum was taken over the $50 \times 50$ µm inset itself. This provides better results when cones are dense and fully resolved (such as near the fovea for Subjects 1 and 2), but is otherwise too small to reveal the ring structure. For consistency, the patches are therefore calculated over the same area here. Cones were resolved at $0^\circ$ eccentricity for Subjects 1 and 2, but not for Subject 3 (inset shown at $0.6^\circ$). The resolving power differs due to variation in illumination and detection NA between subjects and the overall illumination quality of the acquired data, especially at large illumination angles.

\newpage
\newgeometry{top=1cm,bottom=2.5cm, hmargin=3cm}
\restoregeometry

\end{document}